\documentclass{ws-ijmpa}

\usepackage[super]{cite}
\usepackage{xcolor}
\usepackage[verbose,hypertexnames=false]{hyperref}
\hypersetup{colorlinks=false,allbordercolors=blue,pdfborderstyle={/S/U/W 1}}

\begin{document}

\markboth{S{\'a}ndor L\"ok\"os for the PHENIX Collaboration}{Two-kaon femtoscopy in Au+Au collisions at $\sqrt{s_{\rm NN}}=200$ GeV with PHENIX}

%
\catchline{}{}{}{}{}
%

\title{Two-kaon femtoscopy in Au+Au collisions at $\sqrt{s_{\rm NN}}=200$ GeV with PHENIX \footnote{Contribution to the Workshop on Particle Correlations and Femtoscopy, Budapest, 2026.}
}

\author{S{\'a}ndor L\"ok\"os for the PHENIX Collaboration\footnote{
sandor.lokos@uni-mate.hu}
}

\address{Femtoscopy Knowledge Centre, Hungarian University of Agriculture and Life Sciences\\
M\'atrai \'ut 36., Gy\"ongy\"os, 3200, Hungary}

\maketitle

\begin{history}
\received{Day Month Year}
\revised{Day Month Year}
\accepted{Day Month Year}
\published{Day Month Year}
\end{history}

\begin{abstract}
Two-kaon Bose-Einstein correlation functions were studied in $\sqrt{s_{\rm NN}}=$200 GeV Au+Au collisions with PHENIX at the Relativistic Heavy Ion Collider (RHIC) at Brookhaven National Laboratory. The correlation functions were measured as a function of the one-dimensional relative momentum variable in the longitudinal co-moving system where the source is approximately spherical, and were characterized by L\'evy-type correlation functions. The L\'evy-index $\alpha$, the L\'evy scale parameter $R$ and the intercept parameter $\lambda$ were determined in three centrality intervals and three transverse mass ($m_{\rm T}$) intervals, and in two centrality intervals and four $m_{\rm T}$ intervals. The L\'evy stability index $\alpha$ shows no significant dependence on $m_{\rm T}$ or centrality while it is significantly different from the Gaussian ($\alpha=2$) and the Cauchy ($\alpha=1$) special cases in all investigated centrality intervals. The L{\'e}vy scale parameter $R(m_{\rm T})$ decreases with $m_{\rm T}$. Pion and kaon results were compared.
\end{abstract}


\ccode{PACS numbers: 25.75.$-$q, 25.75.Gz, 25.75.Ag}

\section{Introduction}

Measurements of the particle-species dependence of two-particle momentum correlations provide an exceptionally useful technique for investigating the common spatiotemporal structure of the particle-emitting source created in relativistic heavy-ion collisions. The method originates from the field of radio astronomy \cite{HBT}, and intensity correlations were subsequently observed in high-energy particle physics as well \cite{GGLP}. The pioneering theoretical work had been laid out subsequently, led to the foundation of quantum optics and was awarded with a Nobel prize \cite{Glauber,GlauberNobel}.

The traditional approach has been to parametrize the measured correlation functions with Gaussian distributions, however, several results showed that the shape of the correlation function could be described more precisely with L\'evy distributions. The use of L{\'e}vy-type source parametrizations has proved particularly successful \cite{PPG194,PPG232,3D,3part,NA61,STAR,CMS}, however, the appearance of the L\'evy shape is not yet understood. Theoretical studies investigating different assumptions can be found in the literature \cite{EPOS,Tomasik}. The investigation of the particle species dependence might shed light on the underlying physical processes that resulted in non-Gaussian correlation functions, such as rescattering \cite{BrazJournal}, critical behavior \cite{TamasZajc,TamasLevyCrit,Stephanov,RiegerCrit} or others. For further details, see, e.g., Ref.~\refcite{NatureComm}.

\section{Femtoscopy with L\'evy source}

The central object in the statistical description of particle production is the so-called Wigner function or source function depending on position $\textbf{x}$ and momentum $\textbf{p}$, commonly denoted by $S(\textbf{x},\textbf{p})$. It describes the probability of producing a particle in an infinitesimal phase-space volume.

The two-particle momentum distribution functions can be expressed with the source function as \cite{Yano:1978gk}
\begin{align}
    N_2(\textbf{p}_1,\textbf{p}_2) &= \int d^3 \textbf{r}_1, d^3 \textbf{r}_2 S(\textbf{r}_1,\textbf{p}_1)S(\textbf{r}_2,\textbf{p}_2) |\Psi^{(2)}_{\textbf{p}_1,\textbf{p}_2}(\textbf{r}_1,\textbf{r}_2)|^2.
\end{align}
This expressions can be generalized to $n$-particle straightforwardly. Here, $\Psi^{(2)}_{\textbf{p}_1,\textbf{p}_2}(\textbf{r}_1,\textbf{r}_2)$ denotes the symmetrized (for bosons) pair wavefunction. Since we study two-particle correlations, it is convenient to introduce the average and relative momentum variables
\begin{equation}
    \textbf{K}=\frac{1}{2}(\textbf{p}_1+\textbf{p}_2) \hspace{1cm} \textbf{q}=\textbf{p}_1-\textbf{p}_2.
\end{equation}
With the pair source function, where the integral variable $\rho$ is the vector of the center of mass of the pair, defined as
\begin{equation}
    D(\textbf{r},\textbf{K})=\int d^3 \rho S(\rho+\textbf{r}/2,\textbf{K}) S(\rho-\textbf{r}/2,\textbf{K}),
\end{equation}
the form of the two-particle correlation function can be written as
\begin{equation}
    C_2(\textbf{q},\textbf{K})\approx\frac{\int d^3\textbf{r}D(\textbf{r},\textbf{K})|\Psi^{(2)}_{\textbf{q}}(\textbf{r})|^2}{\int d^3\textbf{r}D(\textbf{r},\textbf{K})}.
\end{equation}
The correlation function is smoother in the $\textbf{K}$ variable than in $\textbf{q}$, hence it is measured as a function of $\textbf{q}$, while its parameters are studied as functions of $\textbf{K}$.

In the core-halo picture \cite{TamasCoreHalo}, the source is assumed to decompose into two parts: a core that consists of the promptly produced particles and a halo that contains resonance decay products. Their relative contributions influence the correlation strength parameter that is defined as a fraction of the core
\begin{equation}
    \lambda = f_c^2 = \left(\frac{N_{\rm core}}{N_{\rm core}+N_{\rm halo}}\right)^2.
\end{equation}
The final form of the correlation function can be given using the Bowler-Sinyukov formula \cite{Bowler,Sinyukov} as
\begin{equation}
    C_2(\textbf{q},\textbf{K}) = 1 - \lambda + \lambda \int d^3\textbf{r} D_{\rm core} (\textbf{r},\textbf{K})|\Psi^{(2)}_{\textbf{q}}(\textbf{r})|^2.
\end{equation}

Although $\mathbf q$ and $\mathbf K$ are three-dimensional quantities, a full three-dimensional analysis would have limited precision due to the available statistics. Therefore, the choice of an appropriate one-dimensional relative momentum variable is important. In the presented analysis, the one-dimensional $Q$ relative momentum variable was used that is defined in the longitudinal co-moving system (LCMS) \cite{LCMSpaper} as
\begin{equation}
    Q = \sqrt{\left(p_\textmd{1,x}-p_\textmd{2,x}\right)^2 + (p_\textmd{1,y}-p_\textmd{2,y})^2+q^2_\textmd{long,LCMS}}
\label{eq:Qdef}
\end{equation}
where
\begin{equation}
    q^2_\textmd{long,LCMS}=\frac{4(p_\textmd{1,z}E_2-p_\textmd{2,z}E_1)^2}{(E_1+E_2)^2-(p_{1,z}+p_{2,z})^2}.
\end{equation}
The source was shown to be almost spherical in this frame \cite{3D}. This variable has been used in previous studies \cite{PPG194,PPG232,3D,3part,NA61,STAR,CMS}.

\section{L\'evy parametrization}

Experimental results indicate a power-law-like tail of the source that can be well described by L\'evy-type distribution. Higher-order corrections to the Lévy shape were tested and found to be consistent with zero at first order \cite{PPG194,PPG232}. Phenomenological models based on hydrodynamics and rescattering also support the appearance of such a general source shape on an event-by-event basis \cite{Kincses:2022eqq}. The three-dimensional, spherically symmetric L{\'e}vy distribution is defined through its Fourier transform as
\begin{equation}
    \mathcal{L}(\alpha,R,\textbf{r}) = \int \frac{d^3\textbf{q}}{(2\pi)^3}e^{i\textbf{qr}}e^{-\frac{1}{2}|R\textbf{q}|^\alpha},
\end{equation}
where $R$ is the L\'evy scale parameter and $\alpha$ is the so-called L\'evy index of stability or L\'evy exponent; $\alpha=1$ corresponds to the Cauchy distribution and $\alpha=2$ to the Gaussian case.

Several theoretical explanations have been proposed for deviations of $\alpha$ from the Gaussian limit, including QCD jets, anomalous diffusion, and critical behavior \cite{TamasZajc,TamasLevyCrit,Stephanov,RiegerCrit}. However, there is currently no conclusive experimental evidence that would establish any of these mechanisms as the origin of the observed L{\'e}vy shapes.

\section{Analysis setup}

The two-kaon momentum correlations as a function of the 1D variable $Q$ defined in Eq.~\eqref{eq:Qdef} were measured in Au+Au collisions at $\sqrt{s_{\rm NN}}=200$ GeV, recorded during the Run 10 data-taking period with the PHENIX detector at RHIC. The L\'evy correlation parameters were determined as a function of the transverse mass of the particle pairs ($m_{\rm T}$) and compared to previously measured pion data. The centrality dependence of the parameters was also studied using the number of participant $N_{\rm part}$ as centrality measure. The L\'evy index of stability $\alpha$, the L\'evy scale $R$ and the intercept or core-halo parameter $\lambda$ were obtained with two different $(m_{\rm T},N_{\rm part})$ intervals: four $m_{\rm T}$ intervals from 0.739 GeV to 0.983 GeV in 0-30\% and 30-60\% centrality intervals and three $m_{\rm T}$ intervals from 0.757 GeV to 1.005 GeV in 0-20\%, 20-40\% and 40-60\% centrality intervals.

Experimentally, the correlation functions are constructed as the ratio of the so-called actual and background distributions. Like-sign kaon pairs from the same event constitute the actual distribution $A(Q)$, while the background distribution $B(Q)$ is constructed by pairing like-sign kaons from different events of similar centrality and collision vertex position to suppress correlations unrelated to the femtoscopic signal. The experimental correlation function is defined as
\begin{align}
    C_2(Q)=\frac{A(Q)}{B(Q)}\frac{\int_{Q_{\rm min}}^{Q_{\rm max}} B(Q)}{\int_{Q_{\rm min}}^{Q_{\rm max}} A(Q)},
\end{align}
where $Q_{\rm min}$ and $Q_{\rm max}$ are the limits of the normalization integrals.

Custom single-track and pair selection criteria were applied, similar to those were used in previous analyses \cite{PPG194,PPG232}, whose variations are part of the systematic uncertainties. Variations of the fit range were also included in the systematic uncertainty evaluation.

\section{Experimental results}

The data were parametrized with the L\'evy-type of correlation function that provided statistically acceptable description in all measured centrality and transverse mass intervals in terms of $\chi^2/$NDF and confidence level. The background is assumed to be linear and is described by the parameters $N$ and $\varepsilon$. The parameters of the fitted correlation function were extracted and compared to previously measured pion data \cite{PPG194} in the common 0-30\% centrality interval.

\begin{figure}
    \centering
    \includegraphics[width=0.75\linewidth]{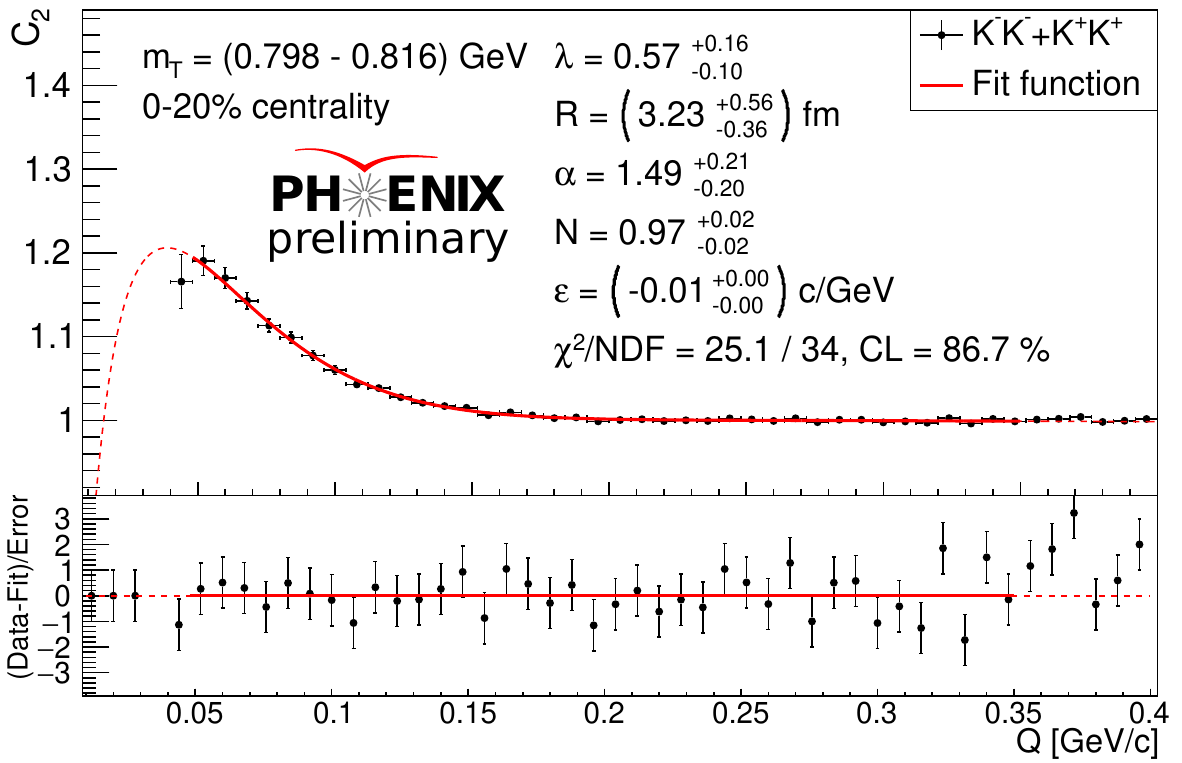}
    \caption{An example fit of the measured data with a Coulomb corrected L\'evy-type correlation function.}
    \label{fig:eg_fit}
\end{figure}

An example fit is shown in Fig.~\ref{fig:eg_fit}. The fit function incorporates the Coulomb correction that was implemented using a recent analytical result \cite{CCcikk}. The solid red line shows the actual range of the fit. The functional form of the fit funtion is
\begin{equation}
    C_2(Q;\lambda,R,\alpha,N,\varepsilon)=1-\lambda+\lambda C_2^{(0)}(Q;R,\alpha,N,\varepsilon) K(Q;R,\alpha)
\end{equation}
where
\begin{equation}
    \hspace{0.3cm} C_2^{(0)}(Q;R,\alpha,N,\varepsilon)=\left(1+\exp\left(-R^\alpha Q^\alpha \right)\right) N(1+\varepsilon Q).
\end{equation}

The parameters of the fit, together with the $\chi^2/$NDF and confidence level that quantify the fit quality, are shown in the plot. It can be seen that the L\'evy $\alpha$ deviates significantly from the special cases of Gaussian and Cauchy. The transverse mass and the centrality dependence of the parameters were extracted and will be discussed in the following sections.

\subsection{The intercept parameter $\lambda$}

\begin{figure}
    \centering
    \includegraphics[width=0.495\linewidth]{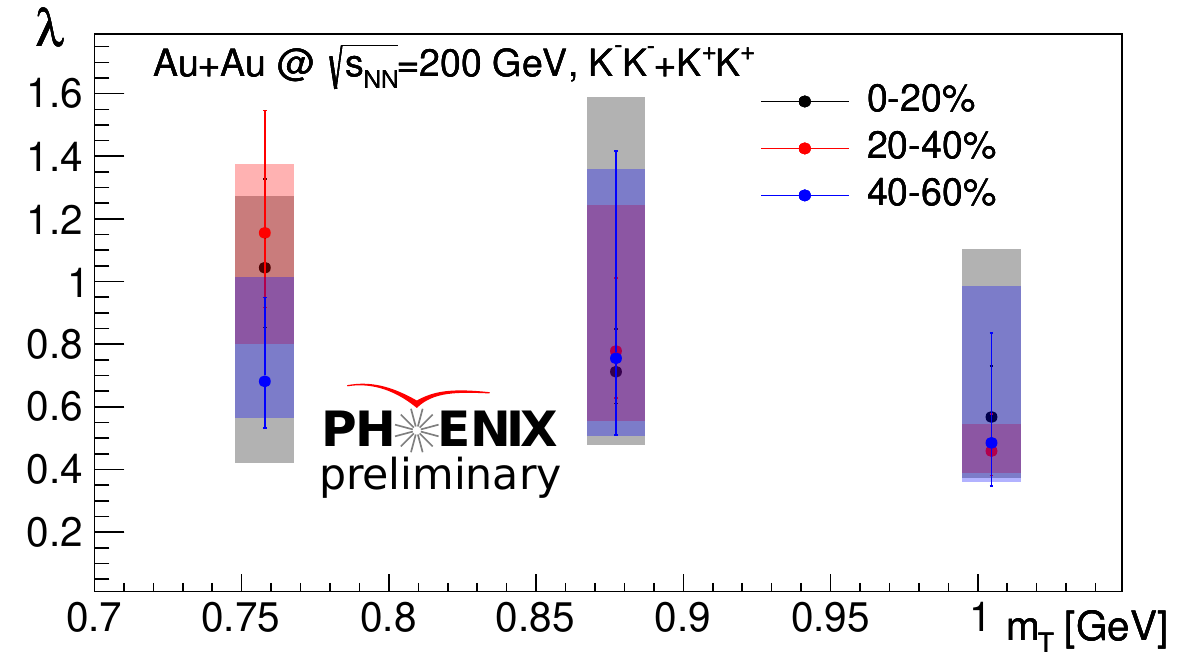}
    \includegraphics[width=0.495\linewidth]{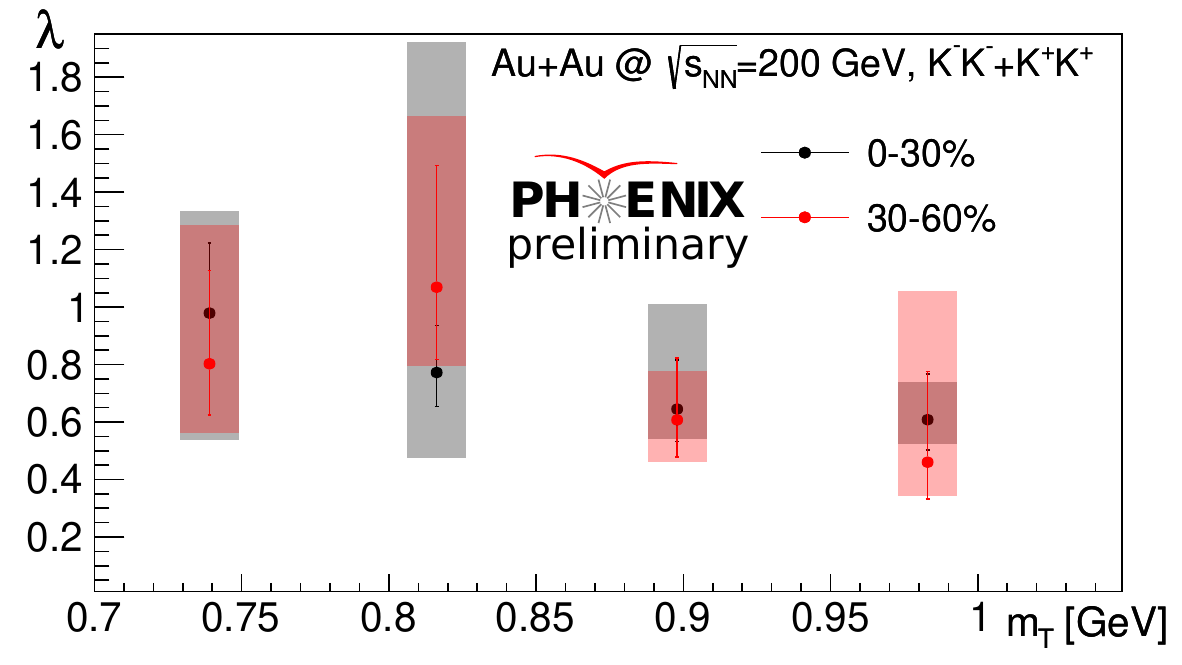}
    \caption{The correlation strength parameter as a function of pair transverse mass for two centrality intervals.}
    \label{fig:lambda}
\end{figure}

\begin{figure}
    \centering
    \includegraphics[width=0.75\linewidth]{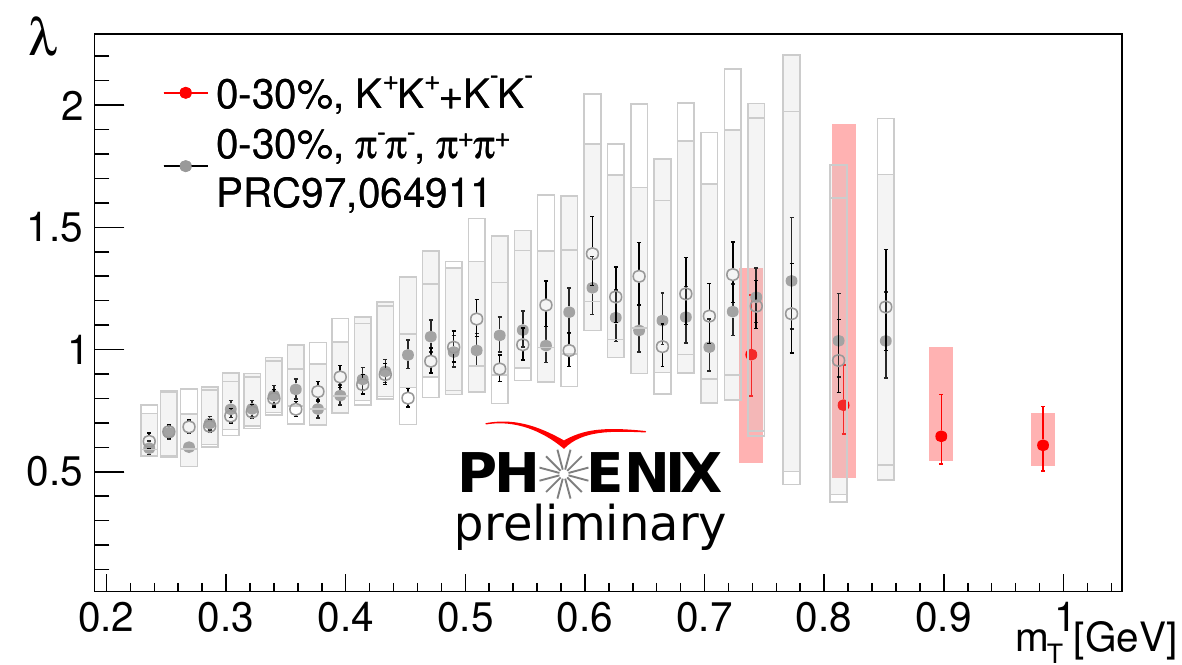}
    \caption{Comparison of the kaon $\lambda$ results with previously published pion results \cite{PPG194} in the 0–30\% centrality class.}
    \label{fig:lambda_pion_kaon}
\end{figure}

The measured intercept parameters are shown in Fig.~\ref{fig:lambda} and the comparison of the 0-30\% centrality interval to the pion data in Fig.~\ref{fig:lambda_pion_kaon}.

The kaon values are lower than the pion values, in agreement with expectations based on previous Gaussian parametrizations \cite{NA44}. A slight decreasing trend can be observed with increasing $m_{\rm T}$ but it is not significant. The kaon intercept values are at or below unity.

In the case of kaons, no mass modification signature is expected, therefore the observed behavior of the parameter as a function of transverse mass and centrality is consistent with expectations.

\subsection{The scale parameter $R$}

\begin{figure}
    \centering
    \includegraphics[width=0.495\linewidth]{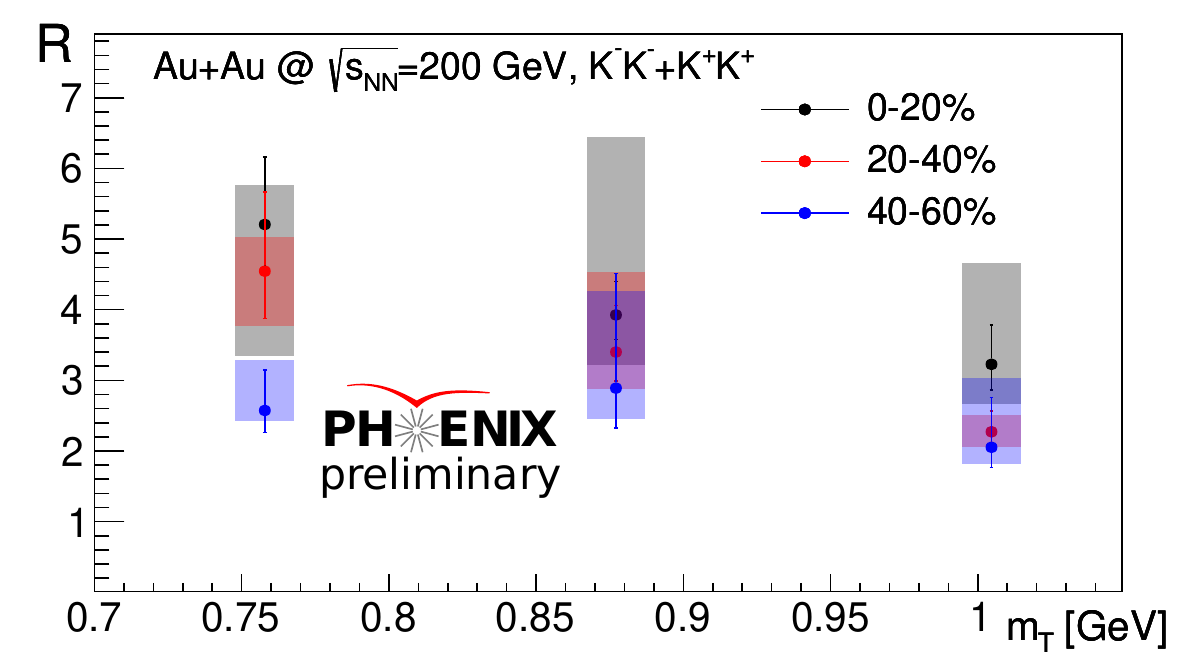}
    \includegraphics[width=0.495\linewidth]{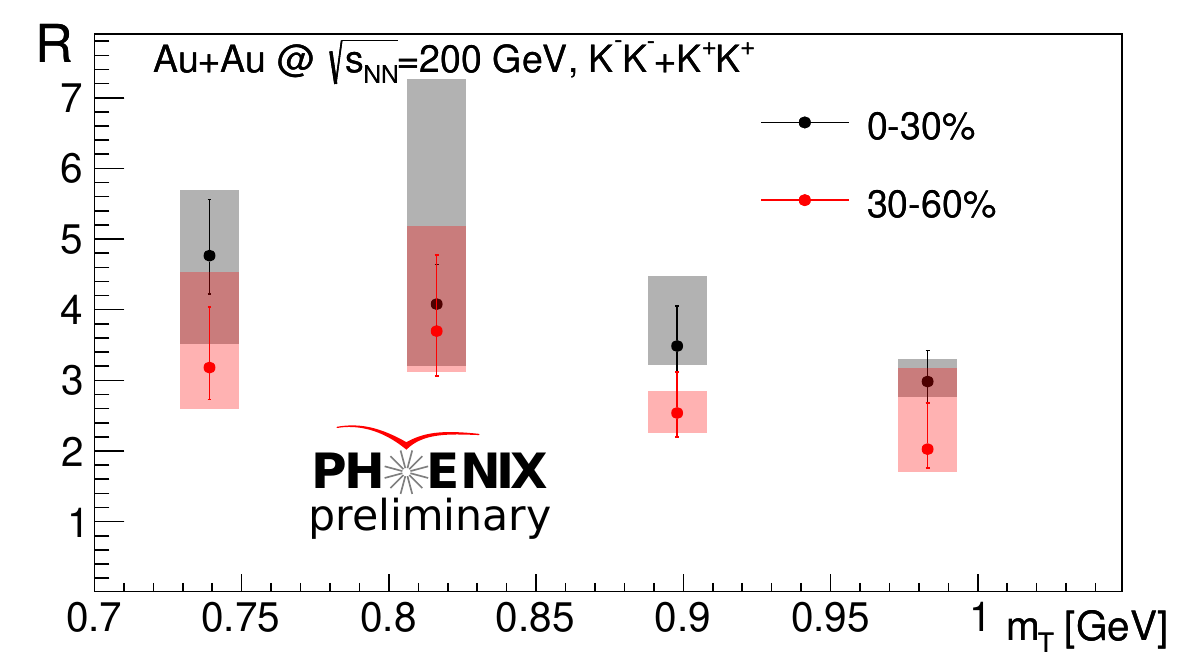}
    \caption{The correlation scale parameter as a function of pair transverse mass for two centrality intervals.}
    \label{fig:R}
\end{figure}

\begin{figure}
    \centering
    \includegraphics[width=0.85\linewidth]{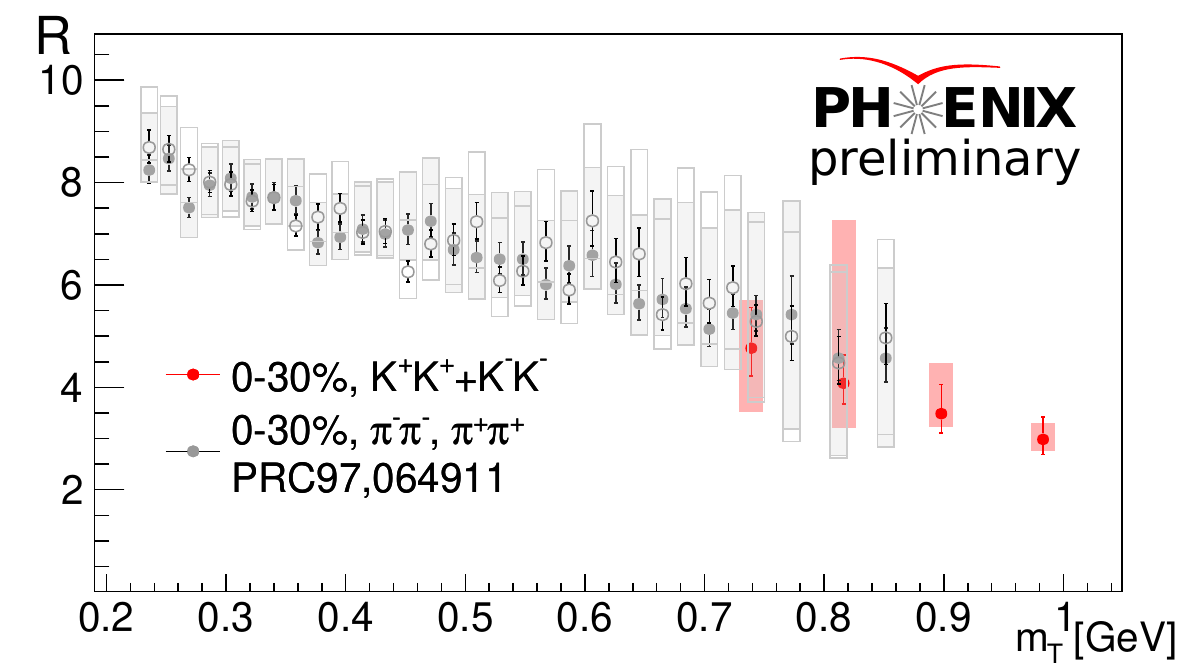}
    \caption{Comparison of the kaon $R$ results with previously published pion results \cite{PPG194} in the 0–30\% centrality class.}
    \label{fig:R_pion_kaon}
\end{figure}

\begin{figure}
    \centering
    \includegraphics[width=0.495\linewidth]{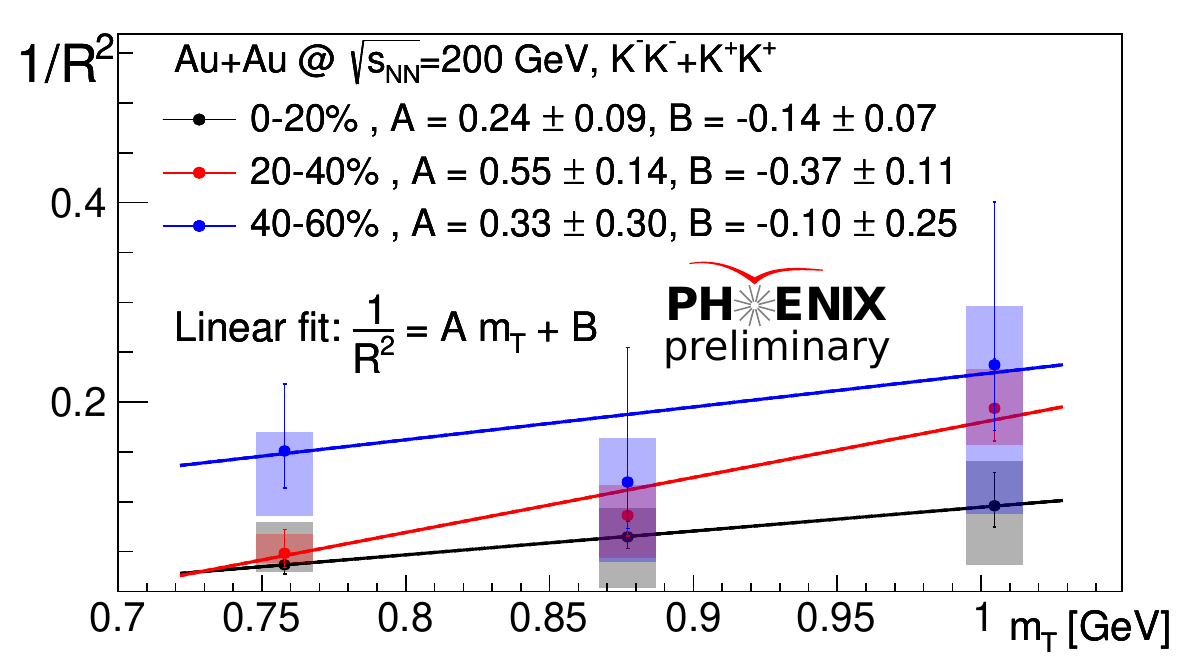}
    \includegraphics[width=0.495\linewidth]{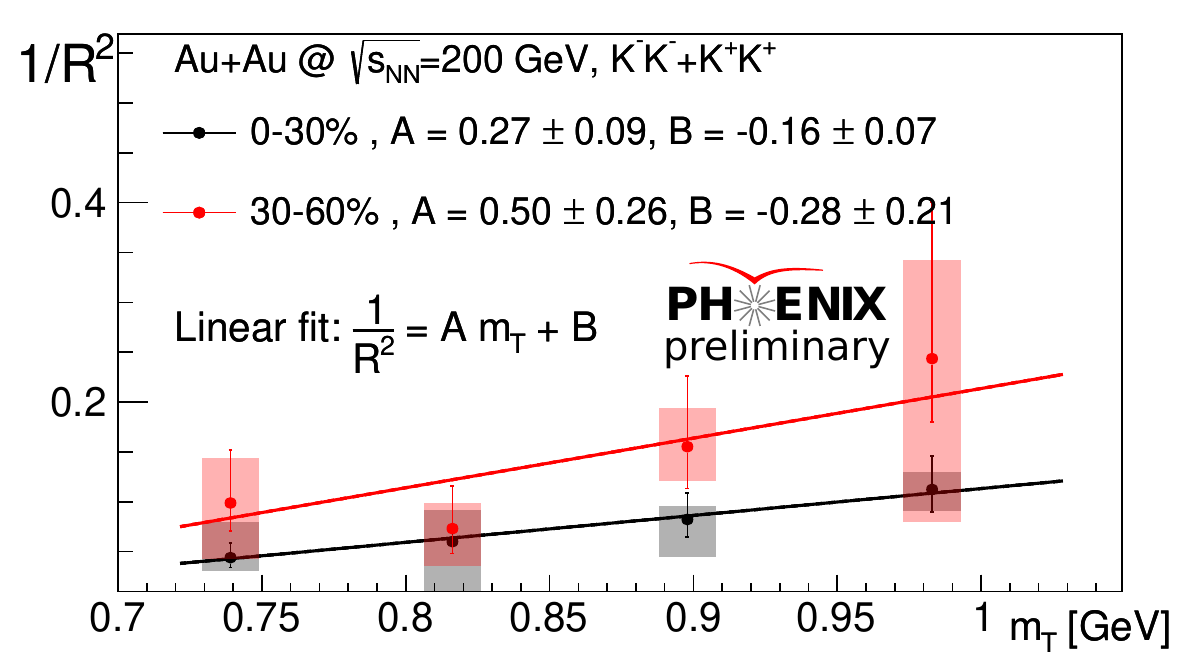}
    \caption{The inverse square of the correlation scale parameter as a function of pair transverse mass for the two centrality intervals.}
    \label{fig:1overR2}
\end{figure}

The measured L\'evy scale parameters are shown in Fig.~\ref{fig:R} and the comparison of the 0-30\% centrality interval to the pion data in Fig.~\ref{fig:R_pion_kaon}. The inverse square of the scale parameter is also shown in Fig.~\ref{fig:1overR2}.

The L{\'e}vy scale parameter is not a root-mean-square width and therefore cannot be directly interpreted as the RMS source size since for $\alpha<2$ the variance of the Lévy distribution diverges. Nevertheless, it exhibits a decreasing trend with increasing transverse mass, similar to that observed for Gaussian source radii. The compatibility of the 0-30\% results may also indicate the appearance of a common L\'evy type of particle emitting source. Similar behavior was also observed in a previous PHENIX analysis using Gaussian parametrizations \cite{PPG082}. These results motivate further theoretical studies to explain the observed common L\'evy behavior.

\subsection{The L\'evy parameter $\alpha$}

\begin{figure}
    \centering
    \includegraphics[width=0.49\linewidth]{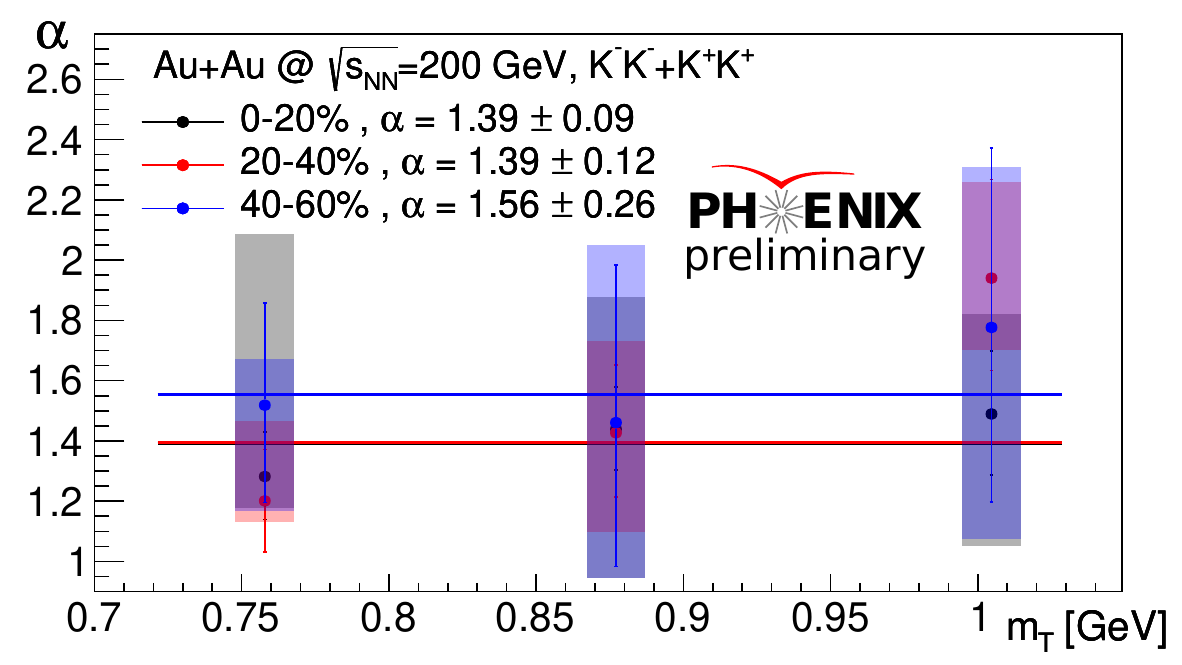}
    \includegraphics[width=0.49\linewidth]{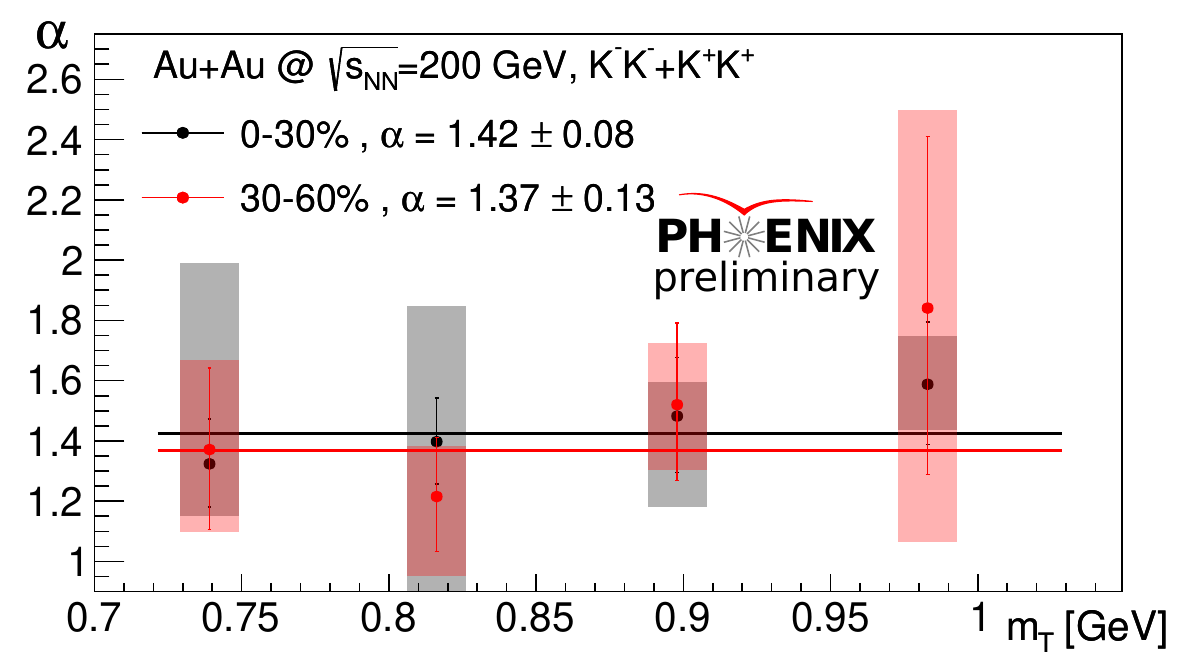}
    \caption{The L\'evy index of stability parameter as a function of pair transverse mass for the two centrality intervals.}
    \label{fig:alpha}
\end{figure}

\begin{figure}
    \centering
    \includegraphics[width=0.75\linewidth]{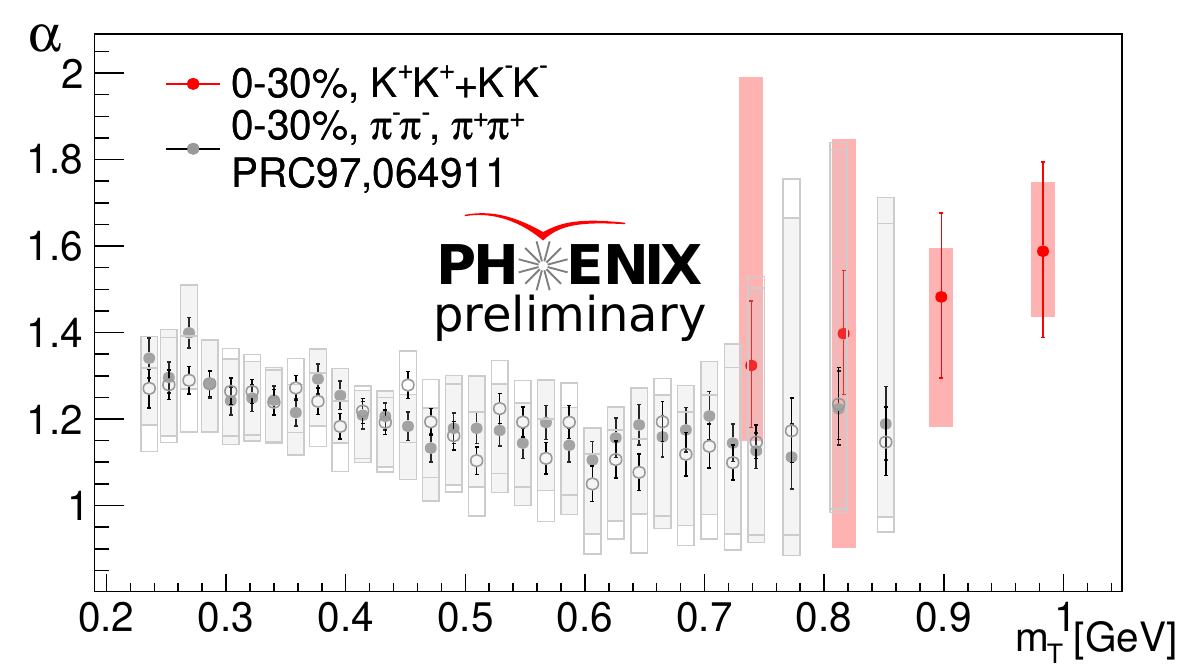}
    \caption{Comparison of the kaon $\alpha$ results with previously published pion results \cite{PPG194} in the 0–30\% centrality class.}
    \label{fig:alpha_pion_kaon}
\end{figure}

The measured L\'evy exponents are shown in Fig.~\ref{fig:alpha} and the comparison of the 0-30\% centrality interval to the pion data in Fig.~\ref{fig:alpha_pion_kaon}.

\begin{figure}
    \centering
    \includegraphics[width=0.495\linewidth]{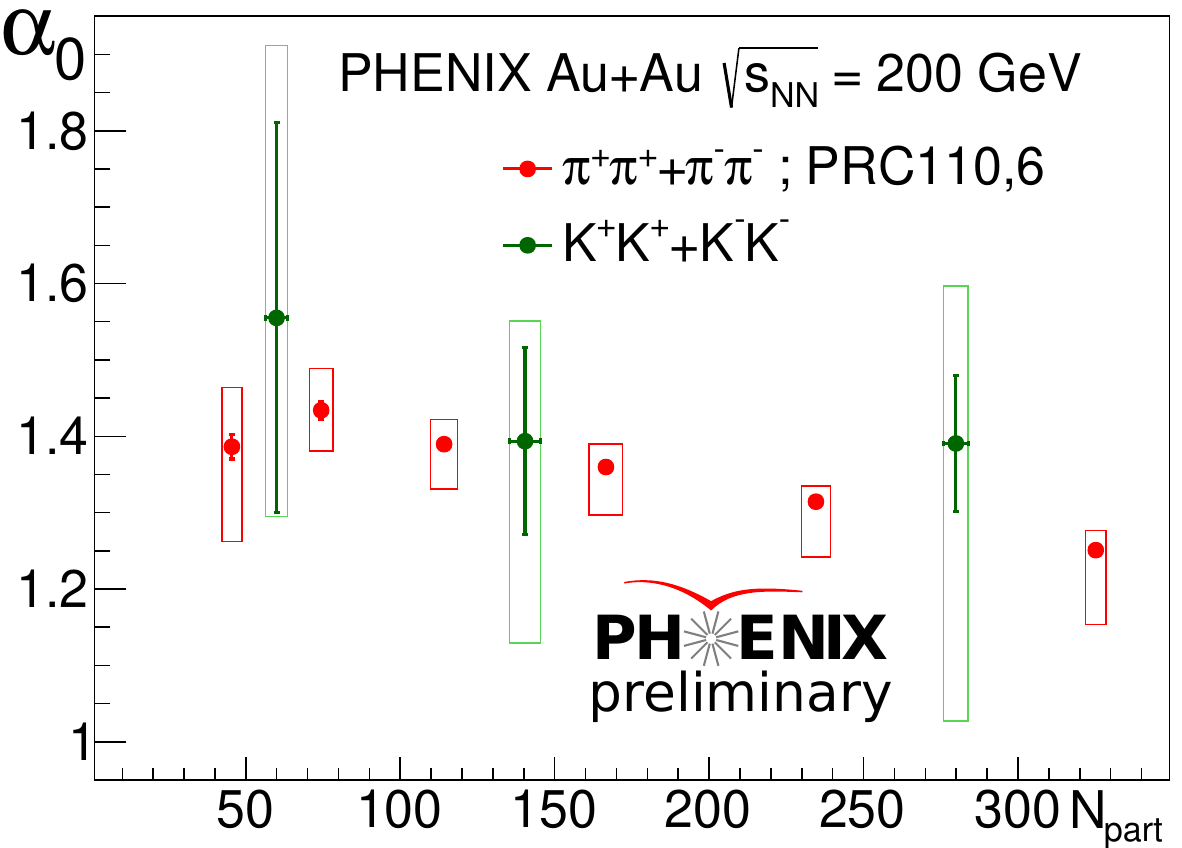}
    \includegraphics[width=0.495\linewidth]{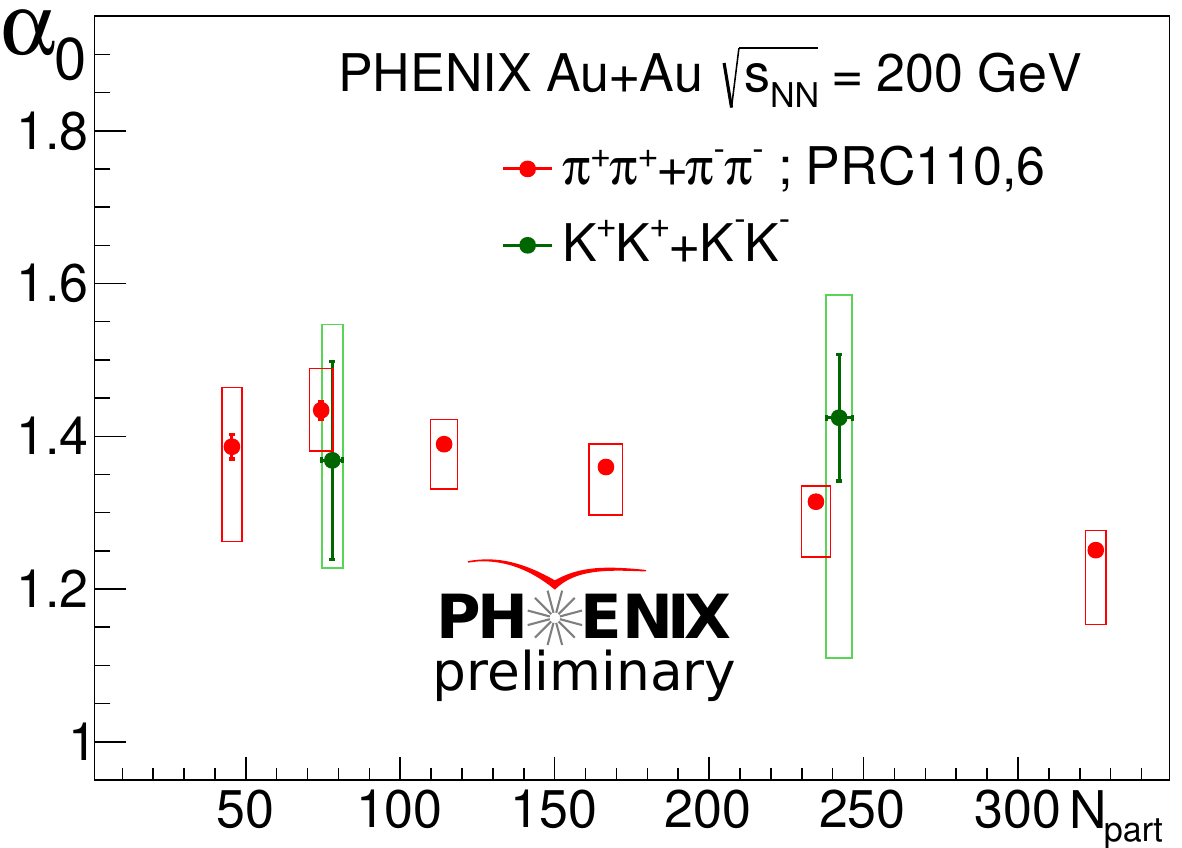}
    \caption{Centrality dependence of the $\alpha_0 = \langle \alpha \rangle_{m_{\rm T}}$ L{\'e}vy exponent $\alpha$ for the two centrality intervals, compared with published pion results \cite{PPG232}.}
    \label{fig:alpha_npart}
\end{figure}

As in the previously published pion results \cite{PPG232}, the $m_{\rm T}$ dependence of $\alpha$ is consistent with a constant, shown as horizontal lines in Fig.~\ref{fig:alpha}. No significant centrality dependence is observed for kaons, as shown in Fig.~\ref{fig:alpha} and Fig.~\ref{fig:alpha_npart}, whereas a significant centrality dependence was observed for pions.

Neither the centrality nor the transverse-mass dependence exhibits a statistically significant deviation from the pion results. However, this is mainly due to the relatively large uncertainties arising from the limited statistics. Models incorporating rescattering predict a lower value of $\alpha$ for kaons than for pions \cite{BrazJournal}. Given the large experimental uncertainties, the available data allow us neither to confirm nor to rule out this hypothesis.

\section{Summary and conclusions}

Two-kaon correlation functions were investigated using three $m_{\rm T}$ intervals in three centrality classes and four $m_{\rm T}$ intervals in two centrality classes. L{\'e}vy-type correlation functions were used to parametrize the data. The L{\'e}vy parameters were determined as functions of $m_{\rm T}$ and $N_{\rm part}$ and compared with previously measured pion data.

The intercept parameter $\lambda$ was found to be less than or equal to unity and generally smaller than the corresponding pion values. The L{\'e}vy scale parameter $R$ was found to be compatible with the pion results and exhibited a similar decreasing trend with increasing transverse mass, which may indicate a common underlying L{\'e}vy-type source. The L{\'e}vy exponent $\alpha$ was found to differ significantly from the Gaussian and Cauchy limits and to be compatible with the pion values, while exhibiting no significant centrality dependence.

The current uncertainties do not yet allow strong conclusions; they are expected to be reduced in the final analysis.

\section*{Acknowledgments}

The author is grateful for the support of the MATE KKP, Gy{\"o}ngy{\"o}s, Hungary.

\end{document}